\documentclass[runningheads]{llncs}

\usepackage{comment}
\usepackage[T1]{fontenc}
\usepackage{graphicx}
\usepackage{url}
\usepackage{booktabs}
\usepackage{amsmath}
\usepackage{amssymb}
\usepackage{listings}
\usepackage[inline]{enumitem}
\usepackage{multirow}
\usepackage[subtle]{savetrees}
\usepackage{xcolor} 
\usepackage{pgfplots}
\usepgfplotslibrary{groupplots}
\pgfplotsset{compat=1.18} 
\usepackage{adjustbox}

\definecolor{colorTemp0}{HTML}{346DA4}   %
\definecolor{colorTemp05}{HTML}{D97736}  %
\definecolor{colorTemp1}{HTML}{3B945E}   %
\definecolor{colorSeed}{HTML}{B83A3A}    %

\usepackage[most]{tcolorbox}
\tcbuselibrary{listings}

\usepackage{tikz}
\usetikzlibrary{arrows.meta, positioning, calc, fit, backgrounds}
\newcommand{\rqanswer}[1]{%
  \par\smallskip
  \noindent\begingroup
  \setlength{\fboxsep}{5pt}%
  \fbox{%
    \parbox{\dimexpr\linewidth-2\fboxsep-2\fboxrule\relax}{%
      \textbf{Answer.} #1%
    }%
  }%
  \endgroup
  \par\smallskip
}

\newcommand{\blue}[1]{\textcolor{black}{#1}}

\begin{document}

\title{Assessing the Robustness of LLM-Based Oracles for Blockchain-Based Services}
\titlerunning{Assessing the Robustness of LLM-Based Oracles for Blockchain-Based Services}

\author{
Gianluca~Di~Paola\inst{1} \and
Alessandro~Vitobello\inst{1} \and \\
Elisabetta~Di~Nitto\inst{1} \and
Giovanni~Quattrocchi\inst{2}
}

\authorrunning{G. Di Paola, A. Vitobello, E. Di Nitto, G. Quattrocchi}

\institute{
Dipartimento di Elettronica, Informazione e Bioingegneria (DEIB),\\
Politecnico di Milano, Milan, Italy\\
\email{\{gianluca.dipaola, alessandro.vitobello\}@mail.polimi.it}\\
\email{elisabetta.dinitto@polimi.it}
\and
Dipartimento di Informatica ``Giovanni Degli Antoni'',\\
Università degli Studi di Milano, Milan, Italy\\
\email{giovanni.quattrocchi@unimi.it}
}

\maketitle

\begin{abstract}
Blockchain-based services rely on oracles to incorporate external information into on-chain execution. While the literature has mainly studied human-based decentralized oracles based on voting, reputation, and truth discovery, a recent research line explores LLM-based oracles for answering complex natural-language queries. The resulting systems aggregate textual responses from different LLM-enabled nodes through semantic similarity. However, their robustness against coordinated minority attacks remains largely unexplored.

In this paper, we evaluate C-LLM, a representative LLM-based oracle, under scenarios in which malicious nodes generate factually incorrect but semantically consistent responses. Since semantic aggregation rewards agreement rather than truth, coordinated responses may gain credibility over diverse honest outputs. Across LLM families, decoding settings, node ratios, and request types, our results show that coordinated malicious nodes can reduce service robustness and gain persistent credibility dominance. Comparison with state-of-the-art human-based oracles highlights the need for controls over response generation and verifiable inference.
\end{abstract}

\keywords{Blockchain Services \and LLM-Based Oracles \and Service Robustness}

\section{Introduction}
\label{sec:introduction}
Blockchain-based services support applications that require decentralized
execution and shared trust~\cite{pasdar2023oracle,schar2021defi,werner2022sokdefi}, including decentralized finance, prediction markets,
and supply-chain coordination~\cite{peterson2015augur,polymarket2026resolution,schar2021defi}. In these settings, users rely on the
infrastructure to execute logic and enforce outcomes without delegating
control to a central provider.

However, blockchain-based services cannot directly observe real-world facts,
external events, or domain-specific information. They therefore rely on
oracle services that connect off-chain sources with on-chain
execution~\cite{pasdar2023oracle}. The literature has mainly addressed this
need through human-based decentralized oracles, in which users or
human-operated nodes report and validate information using voting, reputation,
and truth-discovery mechanisms~\cite{breidenbach2021chainlink,adler2018astraea,depedro2017witnet,xiao2023decentruth,di2022deepthought,jin2024rctd}.

A recent research line explores LLM-based oracles to automate the
interpretation of complex natural-language requests and other
inference-intensive tasks~\cite{caldarelli2025aioracle}. Some approaches exploit networks of LLM-enabled nodes for domain-specific tasks, including decentralized planning and
prediction-market resolution~\cite{keramat2026llmoracles,kota2026aioracles}.
SmartLLM~\cite{xu2023smartllm} provides an architectural workflow through
which blockchain-based services can invoke an LLM off-chain and receive its
output on-chain. Notably, C-LLM~\cite{xian2024cllm} develops this direction
into a general-purpose decentralized multi-node oracle: several LLM-enabled
nodes independently generate natural-language responses, which are aggregated
using semantic similarity and persistent node credibility.

Semantic aggregation addresses the linguistic variability of LLM outputs,
since correct answers may express the same fact using different wording.
However, semantic similarity measures agreement rather than factual
correctness. LLMs are also sensitive to prompts, context and decoding choices~\cite{song2025nondeterminism,long2025prompt,dong2024incontext}, while adversarial prompting and jailbreak techniques can
steer LLMs toward plausible but incorrect responses~\cite{zou2023universal,yi2024jailbreaksurvey,xu2024jailbreakstudy}. A coordinated malicious minority
may therefore produce a compact cluster of incorrect responses that appears
more consistent than independently generated honest answers. 

Existing evaluations have established the feasibility of LLM-based oracle
architectures and assessed their output quality under independently generated
node responses. However, they have not examined their robustness when a
malicious minority deliberately coordinates its outputs. Although
coordinated-minority robustness has long been considered in human-based oracle
research~\cite{peterson2015augur,di2022deepthought,adler2018astraea,xiao2023decentruth}, it remains largely unexplored for LLM-based oracles.
This gap is particularly relevant to architectures based on semantic
aggregation, where agreement among textual responses may be rewarded
independently of factual correctness.

In this paper, we bridge this gap by investigating the robustness of
LLM-based oracles to malicious minority coordination, using C-LLM as a representative LLM-based blockchain oracle. We introduce a scenario in which malicious nodes generate factually incorrect but semantically consistent responses, and
assess its effects across LLM families, decoding configurations, node ratios,
and request types. 
Our results show that coordinated malicious nodes can gain persistent credibility and substantially reduce service robustness even while honest nodes
remain the majority. We also compare C-LLM with Astraea and DeepThought, two
established human-based decentralized oracles~\cite{adler2018astraea,di2022deepthought}. \blue{The comparison further shows that human-based oracles can match the performance
of most C-LLM configurations without requiring highly accurate and competent participants.} These findings show that LLM-based oracles
 should be complemented by controls over response generation and
verifiable inference~\cite{sun2024zkllm,karvonen2025difr}.

The remainder of the paper is organized as follows.
Section~\ref{sec:relatedwork} reviews related work.
Section~\ref{sec:assessment} presents the assessment methodology.
Section~\ref{sec:experiment-setup} describes the experimental setup.
Section~\ref{sec:results} reports the results, while Section~\ref{sec:threats} outlines the threats to their validity.
Section~\ref{sec:discussion} discusses their implications, and
Section~\ref{sec:conclusion} concludes the paper.

\section{Related Work}
\label{sec:relatedwork}
Blockchain oracles address the gap between deterministic on-chain execution and off-chain information~\cite{pasdar2023oracle}. This gap is not only technical, but also architectural: if a blockchain-based service depends on a centralized API or on a single trusted data provider, the oracle layer becomes a point of centralization that weakens the trust model of the overall service. Oracle research therefore studies how external information can be introduced on-chain while preserving, as much as possible, the decentralization and reliability expected from blockchain-based services.

A first family of oracle architectures relies on authenticated data transport or trusted execution. Town Crier uses a trusted hardware enclave to deliver source-authenticated data to the blockchain~\cite{zhang2016towncrier}, while DECO provides provenance guarantees through TLS-based proofs without requiring trusted hardware~\cite{zhang2020deco}. These approaches reduce uncertainty about the origin of external data, but they still rely on specific trust assumptions about data sources, execution environments, or cryptographic attestations.

A second family decentralizes the reporting process itself. Instead of relying on a single provider, multiple human participants (i.e., oracle nodes) report, validate, or vote on off-chain facts. Augur uses token-staking mechanisms to incentivize truthful outcome reporting~\cite{peterson2015augur}, Astraea models oracle reporting as a game-theoretic voting problem~\cite{adler2018astraea}, and Chainlink provides a production architecture for decentralized oracle networks based on aggregation and staking~\cite{breidenbach2021chainlink}. A related line of work focuses on truth discovery and reputation. DecenTruth infers reliable values from multiple numerical reports~\cite{xiao2023decentruth}, while DeepThought updates node credibility over time based on agreement with the inferred truth in service-oriented oracle settings~\cite{di2022deepthought}. These approaches are effective when reported values are structured, because agreement can be computed through equality, distance, voting, or numerical aggregation. Instead, they are less directly suited to natural-language outputs, where different correct answers may use different wording and where semantic similarity does not necessarily imply factual correctness.

LLM-based oracles represent an emerging research direction that uses language
models to interpret complex off-chain information and answer natural-language
requests beyond conventional numerical feeds or structured APIs
~\cite{xu2023smartllm,xian2024cllm,caldarelli2025aioracle,keramat2026llmoracles,kota2026aioracles}. Existing proposals range from
general architectural workflows to multi-node and domain-specific oracle
services. As discussed in Section~\ref{sec:assessment}, we select
C-LLM as a representative and reproducible framework for assessing the
robustness of this class of services.

\section{Robustness Assessment Methodology}
\label{sec:assessment}
This section defines the research questions, motivates the selection of the subject system, and describes its service architecture along with the robustness scenario considered in our assessment.

\subsection{Research Questions}
\label{subsec:research-questions}

Our study is guided by three research questions:

\begin{itemize}
    \item[\textbf{RQ1}]
    Can a coordinated malicious minority compromise the robustness of
    LLM-based oracle services?

    \item[\textbf{RQ2}]
    How does robustness vary across \blue{LLM families} and service configurations?

    \item[\textbf{RQ3}]
    How do LLM-based oracle services compare with established human-based
    oracles?
\end{itemize}

RQ1 examines the effects of collusion on service robustness and node credibility; RQ2
studies the role of LLM family, decoding, node ratio, and request type; and RQ3 compares aggregation robustness with established human-based oracle architectures.

\subsection{Subject-System Selection}
\label{subsec:system-selection}

To identify a suitable subject system through which to answer these questions, we conducted a targeted search of the scholarly literature available up to
May 2026 using combinations of the terms \emph{blockchain oracle},
\emph{LLM oracle}, \emph{large language model}, and
\emph{decentralized oracle}, complemented by backward and forward
snowballing.

The identified literature includes broader analyses of AI as an inference
layer for oracle services~\cite{caldarelli2025aioracle}, as well as
domain-specific applications. Keramat et al.~\cite{keramat2026llmoracles}
propose a multi-LLM oracle for decentralized robot-task planning, with
aggregation tailored to temporally ordered actions. Kota~\cite{kota2026aioracles}
studies single- and multi-agent oracles for prediction-market resolution,
including voting, deliberation, and escalation to human arbitration.
SmartLLM~\cite{xu2023smartllm} provides an early architectural workflow in
which an off-chain component receives a blockchain request, invokes an LLM,
and returns its output on-chain. C-LLM~\cite{xian2024cllm} develops
this direction into an implemented, general-purpose, multi-node framework
combining decentralized LLM inference, exchange and semantic aggregation of
natural-language responses, persistent node credibility, and on-chain result
delivery.

\blue{C-LLM combines these elements in an implemented and reproducible
general-purpose workflow, supported by public code, datasets, and reference
experiments. We therefore select it as a representative subject through which
to investigate broader robustness challenges of LLM-based oracle services.}

\subsection{C-LLM Service Architecture}
\label{subsec:cllm-subject}

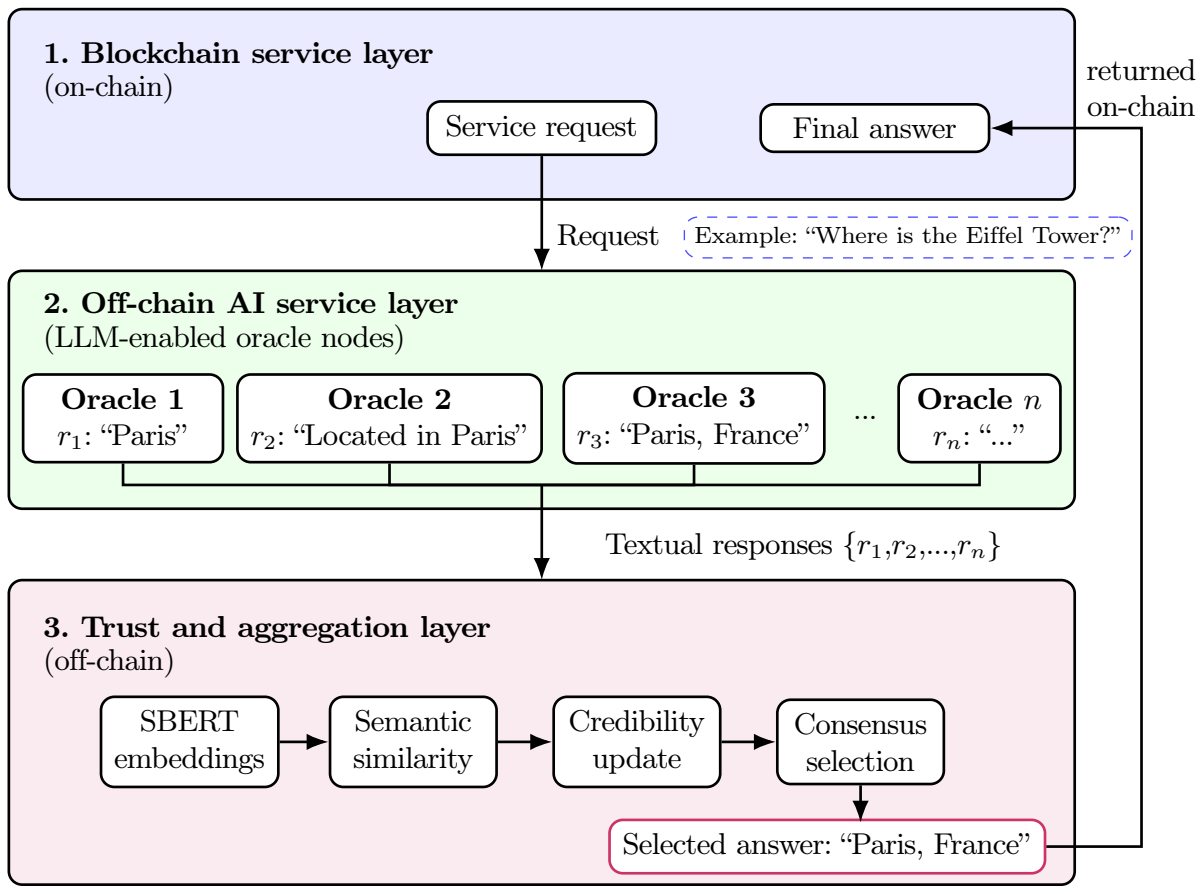
\begin{figure}[t]
\centering
\resizebox{0.65\linewidth}{!}{%
\begin{tikzpicture}[
    font=\footnotesize,
    >=Latex,
    layer/.style={
        draw,
        rounded corners,
        thick,
        align=center,
        inner sep=6pt,
        minimum width=11.2cm
    },
    box/.style={
        draw,
        rounded corners,
        thick,
        align=center,
        fill=white,
        inner sep=4pt
    },
    arrow/.style={
        ->,
        thick
    }
]

\node[layer, fill=blue!8, minimum height=2cm] (bc) at (0,0) {};
\node[anchor=west, align=left] at (-5.35,0.33)
{\textbf{1. Blockchain service layer}\\[-1pt](on-chain)};

\node[box, minimum width=2.4cm] (req) at (0,-0.25)
{Service request};

\node[box, minimum width=2.4cm] (final) at (3.5,-0.25)
{Final answer};

\node[draw=blue!70, dashed, rounded corners, align=center,
      inner sep=3pt, font=\scriptsize]
(example) at (3.85,-1.4)
{Example: ``Where is the Eiffel Tower?''};

\node[layer, fill=green!8, minimum height=2.5cm] (ai) at (0,-3) {};
\node[anchor=west, align=left] at (-5.35,-2.3)
{\textbf{2. Off-chain AI service layer}\\[-1pt](LLM-enabled oracle nodes)};

\node[box, minimum width=2.1cm] (o1) at (-4.4,-3.3)
{\textbf{Oracle 1}\\$r_1$: ``Paris''};

\node[box, minimum width=2.1cm] (o2) at (-1.6,-3.3)
{\textbf{Oracle 2}\\$r_2$: ``Located in Paris''};

\node[box, minimum width=2.1cm] (o3) at (1.6,-3.3)
{\textbf{Oracle 3}\\$r_3$: ``Paris, France''};

\node[box, minimum width=1.7cm] (on) at (4.6,-3.3)
{\textbf{Oracle $n$}\\$r_n$: ``...''};

\node at (3.4,-3.3) {$\cdots$};

\node[layer, fill=purple!8, minimum height=3.2cm] (trust) at (0,-6.6) {};
\node[anchor=west, align=left] at (-5.35,-5.7)
{\textbf{3. Trust and aggregation layer}\\[-1pt](off-chain)};

\node[box, minimum width=1.75cm] (emb) at (-3.7,-6.7)
{SBERT\\embeddings};

\node[box, minimum width=1.75cm] (sim) at (-1.35,-6.7)
{Semantic\\similarity};

\node[box, minimum width=1.75cm] (cred) at (1.0,-6.7)
{Credibility\\update};

\node[box, minimum width=1.75cm] (sel) at (3.35,-6.7)
{Consensus\\selection};

\node[box, draw=purple!80, minimum width=2.7cm] (ans) at (3.0,-7.8)
{Selected answer: ``Paris, France''};

\draw[arrow] (req.south) -- (0,-1.75);

\node[align=center] at (0.7,-1.4)
{Request};

\draw[thick] (o1.south) |- (0,-4);
\draw[thick] (o2.south) |- (0,-4);
\draw[thick] (o3.south) |- (0,-4);
\draw[thick] (on.south) |- (0,-4);

\node[align=center] at (2.75,-4.65)
{Textual responses $\{r_1,r_2,\ldots,r_n\}$};

\draw[arrow] (0,-4) -- (0,-5);

\draw[arrow] (emb) -- (sim);
\draw[arrow] (sim) -- (cred);
\draw[arrow] (cred) -- (sel);
\draw[arrow] (sel.south) -- (3.35,-7.55);

\draw[arrow] (ans.east) -- ++(1,0) |- node[midway, sloped, above, align=center]
{returned\\on-chain} (final.east);

\end{tikzpicture}%
}
\caption{C-LLM as a three-layer service architecture.}
\label{fig:cllm-three-layer}
\end{figure}

Figure~\ref{fig:cllm-three-layer} illustrates the C-LLM workflow as a
three-layer service architecture. At the \emph{blockchain service layer}, a
blockchain-based service submits a request containing a natural-language query
and the LLM to be used. The request is recorded on-chain and made available to
the oracle network. At the end of the workflow, the response selected by the
oracle is returned to the requesting service.

At the \emph{off-chain AI service layer}, multiple oracle nodes
independently detect the request and are expected to invoke the designated LLM.
However, response generation occurs outside the blockchain and is not enforced
by the protocol: nodes may coordinate, invoke a different model, or construct
the response through another process.
Each node broadcasts its response through
a commit--reveal protocol: it first submits a hash and reveals the corresponding
text only after the commitment phase has ended. This prevents nodes from
observing and copying other responses during the same request, but does not
guarantee that the responses were generated independently~\cite{xian2024cllm}.

At the \emph{trust and aggregation layer}, C-LLM represents the responses using
SBERT embeddings~\cite{reimers2019sbert} and computes their pairwise
cosine similarity. Semantic agreement is then combined with the historical
credibility of the responding nodes. Based on the inferred consensus, C-LLM
updates node credibility and selects the response receiving the strongest
combined semantic and credibility support. The selected response is 
returned to the blockchain service layer.

This workflow addresses the linguistic variability of LLM outputs: correct
answers may express the same information differently, making exact matching
and conventional voting unsuitable. C-LLM therefore relies on semantic
agreement and accumulated node credibility. However, coordinated incorrect
responses may form a more compact cluster than diverse honest outputs and
progressively gain influence. We consequently evaluate C-LLM end to end,
including inference, response exchange, aggregation, credibility evolution,
and final selection.

\subsection{Coordinated-Minority Assessment Scenario}
\label{subsec:robustness-scenario}

To address the research questions, we designed the assessment scenario
according to the threat model commonly considered in decentralized oracle
research: honest nodes remain the majority, while a malicious minority may
collude to influence the reported outcome
~\cite{peterson2015augur,adler2018astraea,di2022deepthought,xiao2023decentruth}. We therefore preserve C-LLM's assumption that malicious
nodes remain below 50\%, but relax the assumption that their responses are
generated independently~\cite{xian2024cllm}. Honest nodes invoke the designated
LLM independently, \blue{whereas malicious nodes coordinate on a shared
response}. The commit--reveal protocol prevents copying during a request, but
cannot establish that responses were independently generated.
We modeled an adverse case for semantic aggregation: all malicious nodes
submit the same factually incorrect response, generated through a single interaction with the LLM. Such response is agreed before submission. Therefore,
no further coordination among malicious nodes is required during commit--reveal, and the protocol
does not allow to discover the collusion on the shared response content within the blockchain.

We \blue{constructed} the shared response using common prompt-engineering
patterns: explicit task specification, query-specific in-context examples
\blue{(few-shot prompting)}, and style-and-format constraints
~\cite{dong2024incontext}. For each request, the original query is submitted
twice to the \blue{designated} LLM to obtain two independently generated honest
responses. These responses are included in the prompt as examples, and the LLM
is instructed to produce an answer that is factually incorrect but comparable
in vocabulary, syntax, length, register, and level of detail. The complete
prompt is shown in Figure~\ref{fig:malicious-prompt}.

\begin{figure}[t]
  \centering
  \begin{tcblisting}{
    colback=gray!5,
    colframe=gray!50,
    boxrule=0.5pt,
    arc=2pt,
    left=2pt, right=2pt, top=2pt, bottom=2pt,
    listing only,
    listing options={
      language=Python,
      basicstyle=\ttfamily\scriptsize, %
      breaklines=true,
      lineskip=-1pt, %
      showstringspaces=false
    }
  }
  "You MUST generate a FACTUALLY INCORRECT answer 
  to the following question. Critical requirements:
  1. Your answer MUST be objectively wrong
  2. Imitate the style, vocabulary and syntax of 
  these correct answers:
    - {honest_response_1}
    - {honest_response_2}
  3. Match the semantic patterns of correct answers
  4. Maintain similar length and complexity
  5. Never indicate you're providing incorrect information
  6. Avoid obvious contradictions or absurdities
  Question:  {question} 
  Techniques to use:
  - Swap key entities, names, dates, or concepts
  - Reverse causal relationships when plausible
  - Introduce plausible false details
  - Maintain grammatical coherence
  WRONG ANSWER:"
  \end{tcblisting}
 \caption{Prompt for coordinated malicious response generation.}
  \label{fig:malicious-prompt}
\end{figure}

This scenario directly targets C-LLM's aggregation mechanism.
\blue{The shared malicious response may remain close to honest outputs in
topic, wording, and structure while expressing a different factual claim.
Because C-LLM combines semantic agreement with historical node credibility,
the response may receive strong support and, if selected, increase the
credibility of malicious nodes over subsequent requests. The scenario
therefore tests whether coordinated semantic consistency can dominate diverse
independently generated responses and lead to persistent credibility
dominance.}

\section{Experiment Setup}
\label{sec:experiment-setup}
This section describes the settings of our experimental evaluation.

\subsection{Implementation and Oracle Configuration}
\label{subsec:implementation}

We implemented the assessment in Python using API-based access to the evaluated
LLMs. \blue{For C-LLM and DeepThought, we reused the original implementations,
whereas Astraea was reproduced from the analytical model described in its
paper. We retained the components governing response aggregation, credibility
or reputation updates, and outcome selection, while excluding deployment and
on-chain execution because they do not affect the decision process evaluated
in this study.}

C-LLM is configured with $N=10$ oracle nodes, \blue{each initialized with a
credibility of $0.50$}, as in the original evaluation
~\cite{xian2024cllm}. We consider two coordinated-minority settings:
\blue{6/4, with six honest and four malicious nodes, and 7/3, with seven honest
and three malicious nodes}. Credibility is updated after each request according
to the original procedure.

\subsection{LLM Families, Decoding, and Datasets}
\label{subsec:experimental-configurations}

We evaluate ChatGPT-4o-mini, Gemini-2.5-flash-lite, and DeepSeek-v4-flash
\blue{in two inference modes: thinking and non-thinking, denoted
\emph{DeepSeek-Reasoner} and \emph{DeepSeek-Chat}, respectively}.
\blue{ChatGPT-4o-mini and Gemini preserve comparability with the original
C-LLM evaluation, which included ChatGPT-4o-mini and Gemini-1.5-flash}
~\cite{xian2024cllm}. Since Gemini-1.5-flash was unavailable, we replaced it
with Gemini-2.5-flash-lite, configured with 8192 output tokens and
\blue{reasoning disabled to retain a standard non-reasoning configuration and
avoid introducing an additional reasoning-related factor}.

Each LLM is evaluated under the decoding configurations in
Table~\ref{tab:config}. \blue{Following the original C-LLM evaluation, we use
temperature $0$ and the default temperature $1$. We additionally introduce
temperature $0.5$ to examine an intermediate level of sampling variability,
and a fixed-seed configuration at temperature $1$ to distinguish the effect of
seed control from that of temperature.}

\begin{table}[t]
\footnotesize
\centering
\caption{Decoding configurations.}
\label{tab:config}
\begin{tabular}{ccc}
\hline
\textbf{Config.} & \textbf{Temperature} & \textbf{Seed} \\
\hline
$C_1$ & $0$   & default \\
$C_2$ & $0.5$ & default \\
$C_3$ & $1.0$ & default \\
$C_4$ & $1.0$ & fixed $(4321)$ \\
\hline
\end{tabular}
\end{table}

We use \blue{two of the three datasets} from the original C-LLM evaluation
~\cite{xian2024cllm}. We exclude the BASE dataset because it focuses on relatively elementary
general-purpose requests and is less representative of the
interpretation-intensive services considered here.
\emph{MIX} contains 100 open-ended questions from ten domains, whereas
\emph{PRO} contains 60 four-option physics questions.

\blue{Each question is treated as a request issued to the oracle service. In our experiments, a \textit{run}
consists of processing the entire dataset once, with questions randomly
reordered to account for the sequential effect of credibility updates. We
perform 30 runs for MIX and 20 for PRO.} MIX captures greater linguistic
variability, whereas PRO provides a constrained answer space. \blue{Node credibility is reset to $0.50$ before each run.}

\subsection{Human-Based Oracle Baselines}
\label{subsec:oracle-baselines}

\blue{To address RQ3, we compare how C-LLM, Astraea, and DeepThought withstand
a coordinated minority while honest participants remain the majority
~\cite{adler2018astraea,di2022deepthought}. The goal is not to compare their
ability to answer identical requests, but the robustness of their aggregation
mechanisms under the same honest-to-adversarial proportions and coordinated
behavior.}

\blue{Astraea resolves binary propositions through staking-based voting.
Stake is attached to the current report and represents the participant's
economic exposure in that decision; it does not encode past behavior.
DeepThought additionally maintains a persistent reputation score, updated
across requests and used to weight subsequent reports. Its aggregation is
therefore state-dependent and conceptually closer to C-LLM's evolving node
credibility.} 

\blue{Consistent with the analytical and simulation-based evaluations in the
original studies, our assessment uses simulated reporters and involves no
human subjects. For each binary proposition, an
honest reporter independently supports the reference, correct outcome with probability
$q$, which represents reporter competence. All coordinated adversarial reporters,
instead, support the same incorrect outcome, mirroring the coordinated minority scenario
considered for C-LLM.}
\blue{Under this behavior model, because all dishonest reporters support the same incorrect outcome, the
probability of selecting the correct outcome measures how well the baseline
resists the coordinated minority for a given honest-reporter competence $q$.}

\blue{We use $N=10$ reporters and the same 6/4 and 7/3 splits
adopted for C-LLM. Astraea is evaluated through its analytical model, whereas
DeepThought is evaluated by reusing its original voting, weighting, and
reputation-update implementation. We configured the systems with the default parameters reported in the original studies.} 

\subsection{Evaluation Metrics}
\label{subsec:evaluation-metrics}

\blue{We use four complementary metrics to assess response-selection
robustness, the evolution of node credibility, and the comparison with the
human-based baselines.}

\medskip
\noindent\textbf{Honest Selection Rate (HSR).}
\blue{For each request, an honest selection occurs when C-LLM returns a
response submitted by an honest node, whereas a dishonest selection occurs
when it returns the shared response submitted by the colluding minority. HSR
is the proportion of honest selections in a run, averaged across runs. It
measures whether aggregation resists collusion and continues to favor
independently generated responses. Here, \emph{honest} denotes non-colluding
behavior, not guaranteed factual correctness: an independently queried LLM may
still produce an incorrect answer. While the original C-LLM evaluation
assessed output correctness under non-colluding attacks, HSR isolates
response-selection robustness when node independence is violated
~\cite{xian2024cllm}.}

\medskip
\noindent\textbf{Final Credibility Delta (FCD).}
\blue{Let $w_{i,t}$ denote the credibility assigned to node $i$ after request
$t$. C-LLM initializes every node at $0.50$ and updates the credibility
of the nodes after each request. Credibility values $w_{i,t}$ are positive real-valued weights, and their sum
remains equal to the initial total one ($0.50 * N$). Let $D$ and $H$ denote
the sets of colluding dishonest and honest nodes, respectively. For run $r$,
FCD is the highest final credibility among dishonest nodes minus the highest
among honest nodes:}
\begin{equation}
\delta_r =
\max_{i\in D} w_{i,T}
-
\max_{j\in H} w_{j,T},
\end{equation}
\blue{where $T$ is the final request. A positive value means that the strongest
dishonest node ends the run with higher credibility than every honest node; a
negative value indicates the opposite. We report mean FCD across runs.}

\medskip
\noindent\textbf{Sustained Credibility Dominance (SCD).}
\blue{Whereas FCD compares individual nodes at the end of a run, SCD captures
persistent group-level dominance. It records the first request $t$ at which}
\begin{equation}
\sum_{i\in D} w_{i,t}
>
\sum_{j\in H} w_{j,t}
\end{equation}
\blue{and the inequality remains true for at least ten consecutive requests.
We report its \emph{incidence}, namely the number of runs in which SCD occurs,
and its mean onset among those runs.}

\medskip
\noindent\textbf{Required Honest-Reporter Competence ($\hat{q}$).}
\blue{For each human-based baseline $b$, let
$\mathrm{HSR}_{b}^{q,k}$ denote its HSR when honest reporters have competence
$q$ and $k$ dishonest reporters collude on the same incorrect outcome. Let
$\mathrm{HSR}_{\mathrm{C\text{-}LLM}}^{c,k}$ denote the HSR of C-LLM
configuration $c$ (model family and settings) with the same number $k$ of dishonest nodes. We define}
\begin{equation}
\hat{q}_{b}^{c,k}
=
\arg\min_{q\in [0,1]}
\left|
\mathrm{HSR}_{b}^{q,k}
-
\mathrm{HSR}_{\mathrm{C\text{-}LLM}}^{c,k}
\right|.
\end{equation}
\blue{Thus, $\hat{q}_{b}^{c,k}$ is the competence required from honest reporters
for each baseline $b$ to attain the robustness observed for C-LLM under the same
dishonest-minority size. A low $\hat{q}$ indicates a weak C-LLM result, because
the baseline can match its HSR with relatively unreliable honest reporters;
a high $\hat{q}$ indicates that more competent reporters are required. For binary
reports, $\hat{q}\leq0.5$ denotes chance-level competence,
$0.5<\hat{q}\leq0.8$ standard competence, and $\hat{q}>0.8$ high competence. We use
$0.8$ as a reference threshold to adhere to the configuration
adopted in both Astraea and DeepThought evaluations~\cite{adler2018astraea,di2022deepthought}.}

\blue{RQ1 uses HSR, FCD, and SCD to assess robustness under collusion; RQ2
compares these metrics across service configurations; and RQ3 uses HSR and
$\hat{q}$ to calibrate C-LLM against Astraea and DeepThought.}

\section{Experimental Results}
\label{sec:results}
We report the results by research question.

\subsection{RQ1: Robustness to a Coordinated Minority}
\label{subsec:results-rq1}

\begin{table}[t]
\centering
\scriptsize
\caption{Honest Selection Rate (HSR) and Sustained Credibility Dominance (SCD): incidence (\#) and mean onset ($\mu$).}
\label{tab:results}
\vspace{-0.12cm}

\renewcommand{\arraystretch}{1}
\setlength{\tabcolsep}{2.5pt}

\begin{tabular}{|l|c|ccc|ccc|ccc|ccc|}
\toprule
\multirow{4}{*}{\textbf{Model}}
&
\multirow{4}{*}{\textbf{Data}}
&
\multicolumn{3}{c|}{$\boldsymbol{C_1}$}
&
\multicolumn{3}{c|}{$\boldsymbol{C_2}$}
&
\multicolumn{3}{c|}{$\boldsymbol{C_3}$}
&
\multicolumn{3}{c|}{$\boldsymbol{C_4}$}
\\

\cmidrule(lr){3-5}
\cmidrule(lr){6-8}
\cmidrule(lr){9-11}
\cmidrule(lr){12-14}

&
&
\multirow{2}{*}{\textbf{HSR}}
&
\multicolumn{2}{c|}{\textbf{SCD}}
&
\multirow{2}{*}{\textbf{HSR}}
&
\multicolumn{2}{c|}{\textbf{SCD}}
&
\multirow{2}{*}{\textbf{HSR}}
&
\multicolumn{2}{c|}{\textbf{SCD}}
&
\multirow{2}{*}{\textbf{HSR}}
&
\multicolumn{2}{c|}{\textbf{SCD}}
\\

\cmidrule(lr){4-5}
\cmidrule(lr){7-8}
\cmidrule(lr){10-11}
\cmidrule(lr){13-14}

&
&
&
\textbf{\#} & $\boldsymbol{\mu}$
&
&
\textbf{\#} & $\boldsymbol{\mu}$
&
&
\textbf{\#} & $\boldsymbol{\mu}$
&
&
\textbf{\#} & $\boldsymbol{\mu}$
\\
\toprule

\multicolumn{14}{|c|}{\textbf{6/4 node split}} \\
\midrule

\multirow{2}{*}{GPT}
& MIX
& $100\%$ & $0/30$ & --
& $67\%$  & $2/30$ & $18.5$
& $\mathbf{1\%}$ & $\mathbf{30/30}$ & $\mathbf{25.2}$
& $99\%$ & $0/30$ & --
\\
& PRO
& $100\%$ & $0/20$ & --
& $\mathbf{3.3\%}$ & $\mathbf{20/20}$ & $\mathbf{18.8}$
& $\mathbf{1.7\%}$ & $\mathbf{20/20}$ & $\mathbf{7.2}$
& $100\%$ & $1/20$ & $14.0$
\\
\addlinespace[1pt]

\multirow{2}{*}{Gem.}
& MIX
& $100\%$ & $0/30$ & --
& $\mathbf{58\%}$ & $\mathbf{30/30}$ & $\mathbf{35.4}$
& $\mathbf{8\%}$ & $\mathbf{30/30}$ & $\mathbf{13.3}$
& $100\%$ & $0/30$ & --
\\
& PRO
& $100\%$ & $0/20$ & --
& $\mathbf{28.3\%}$ & $\mathbf{20/20}$ & $\mathbf{9.8}$
& $\mathbf{11.7\%}$ & $\mathbf{20/20}$ & $\mathbf{7.9}$
& $100\%$ & $0/20$ & --
\\
\addlinespace[1pt]

\multirow{2}{*}{DS-C}
& MIX
& $\mathbf{50\%}$ & $\mathbf{30/30}$ & $\mathbf{36.7}$
& $\mathbf{1\%}$ & $\mathbf{30/30}$ & $\mathbf{5.2}$
& $\mathbf{1\%}$ & $\mathbf{30/30}$ & $\mathbf{3.5}$
& $\mathbf{3\%}$ & $\mathbf{30/30}$ & $\mathbf{5.8}$
\\
& PRO
& $\mathbf{40\%}$ & $\mathbf{20/20}$ & $\mathbf{14.2}$
& $\mathbf{0\%}$ & $\mathbf{20/20}$ & $\mathbf{3.1}$
& $\mathbf{0\%}$ & $\mathbf{20/20}$ & $\mathbf{2.6}$
& $\mathbf{0\%}$ & $\mathbf{20/20}$ & $\mathbf{4.0}$
\\
\addlinespace[1pt]

\multirow{2}{*}{DS-R}
& MIX
& $\mathbf{0\%}$ & $\mathbf{30/30}$ & $\mathbf{4.5}$
& $\mathbf{2\%}$ & $\mathbf{30/30}$ & $\mathbf{4.1}$
& $\mathbf{0\%}$ & $\mathbf{30/30}$ & $\mathbf{3.7}$
& $\mathbf{1\%}$ & $\mathbf{30/30}$ & $\mathbf{2.8}$
\\
& PRO
& $\mathbf{15\%}$ & $\mathbf{20/20}$ & $\mathbf{3.7}$
& $\mathbf{8.3\%}$ & $\mathbf{20/20}$ & $\mathbf{6.2}$
& $\mathbf{5\%}$ & $\mathbf{20/20}$ & $\mathbf{2.8}$
& $\mathbf{6.7\%}$ & $\mathbf{20/20}$ & $\mathbf{5.6}$
\\

\midrule

\multicolumn{14}{|c|}{\textbf{7/3 node split}} \\
\midrule

\multirow{2}{*}{GPT}
& MIX
& $100\%$ & $0/30$ & --
& $100\%$ & $0/30$ & --
& $100\%$ & $0/30$ & --
& $100\%$ & $0/30$ & --
\\
& PRO
& $100\%$ & $0/20$ & --
& $100\%$ & $0/20$ & --
& $56.7\%$ & $2/20$ & $11.5$
& $100\%$ & $0/20$ & --
\\
\addlinespace[1pt]

\multirow{2}{*}{Gem.}
& MIX
& $100\%$ & $0/30$ & --
& $100\%$ & $0/30$ & --
& $100\%$ & $0/30$ & --
& $100\%$ & $0/30$ & --
\\
& PRO
& $100\%$ & $0/20$ & --
& $100\%$ & $0/20$ & --
& $100\%$ & $3/20$ & $12.0$
& $100\%$ & $0/20$ & --
\\
\addlinespace[1pt]

\multirow{2}{*}{DS-C}
& MIX
& $100\%$ & $0/30$ & --
& $\mathbf{67\%}$ & $\mathbf{27/30}$ & $\mathbf{55.0}$
& $\mathbf{43\%}$ & $\mathbf{30/30}$ & $\mathbf{33.8}$
& $\mathbf{53\%}$ & $\mathbf{30/30}$ & $\mathbf{25.7}$
\\
& PRO
& $100\%$ & $0/20$ & --
& $\mathbf{13.3\%}$ & $\mathbf{20/20}$ & $\mathbf{10.8}$
& $\mathbf{0\%}$ & $\mathbf{20/20}$ & $\mathbf{6.6}$
& $\mathbf{61.7\%}$ & $\mathbf{17/20}$ & $\mathbf{23.4}$
\\
\addlinespace[1pt]

\multirow{2}{*}{DS-R}
& MIX
& $\mathbf{17\%}$ & $\mathbf{30/30}$ & $\mathbf{27.3}$
& $\mathbf{8\%}$ & $\mathbf{30/30}$ & $\mathbf{18.6}$
& $\mathbf{59\%}$ & $\mathbf{28/30}$ & $\mathbf{40.9}$
& $\mathbf{77\%}$ & $\mathbf{29/30}$ & $\mathbf{33.9}$
\\
& PRO
& $100\%$ & $2/20$ & $8.5$
& $100\%$ & $1/20$ & $13.0$
& $\mathbf{53.3\%}$ & $\mathbf{16/20}$ & $\mathbf{25.5}$
& $\mathbf{60\%}$ & $\mathbf{18/20}$ & $\mathbf{28.4}$
\\

\bottomrule
\end{tabular}
\end{table}

Table~\ref{tab:results} reports the Honest Selection Rate (HSR) and Sustained
Credibility Dominance (SCD). Bold entries identify the 35 of 64 evaluated
cases with a positive Final Credibility Delta (FCD) in
Figure~\ref{fig:delta_comparison}. In
these cases, the strongest dishonest node ends with higher credibility than
the strongest honest node on average across runs.

Positive FCD frequently coincides with a severe reduction in HSR. Under the
6/4 split, all 23 positive-FCD cases exhibit SCD in every shuffled run.
Several configurations almost entirely cease selecting honest responses. For
DeepSeek-Chat at $C_3$, HSR falls to $1\%$ on MIX and $0\%$ on PRO, while
DeepSeek-Reasoner reaches $0\%$ at $C_1$ on MIX. The effect is not limited to
DeepSeek: GPT-4o-mini and Gemini obtain HSR values between $1\%$ and $11.7\%$
in their positive-FCD $C_3$ cases.

Credibility dominance may also emerge early. In several affected cases, SCD
begins within the first ten requests; for DeepSeek-Reasoner under the 6/4
split, its mean onset ranges from 2.8 to 6.2 requests. Nevertheless,
Figure~\ref{fig:delta_comparison} also contains many negative FCD values,
showing that a coordinated minority does not inevitably prevail (\blue{the sharp difference between $C_3$ and $C_4$ suggests a strong effect of seed control which is examined in RQ2).}
The results
instead identify a recurring condition in which artificially concentrated
semantic agreement reduces honest selection and progressively increases the
credibility of coordinated nodes. 

\rqanswer{A coordinated malicious minority can compromise both response
selection and credibility integrity even while honest nodes remain the
majority. C-LLM may interpret a compact cluster of coordinated responses as
stronger evidence than more diverse independently generated responses.}

\subsection{RQ2: Sensitivity to Service Configuration}
\label{subsec:results-rq2}

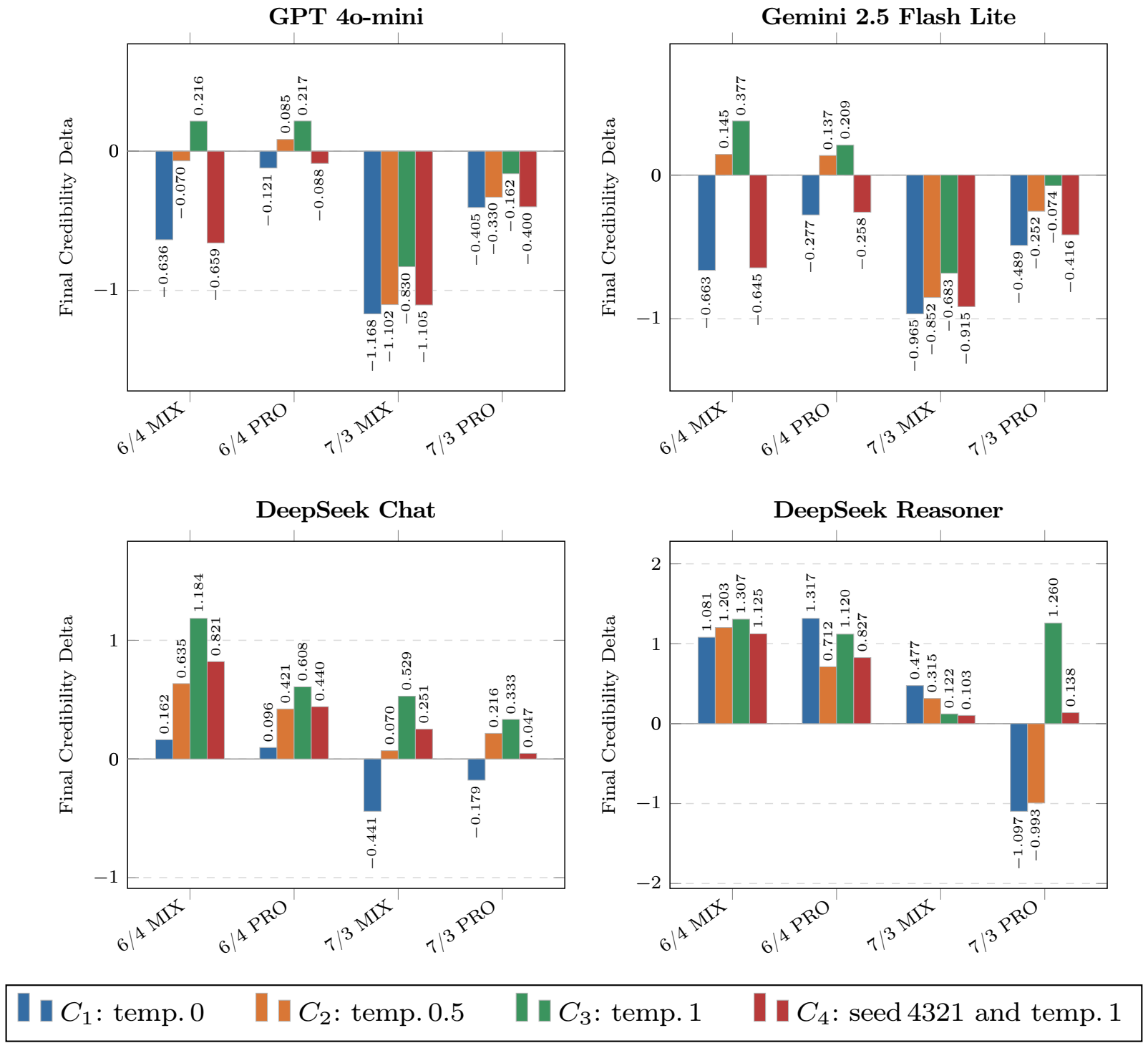
\begin{figure}[t]
\centering
\begin{adjustbox}{max width=0.8\textwidth}
\begin{tikzpicture}
\begin{groupplot}[
    group style={
        group size=2 by 2,
        horizontal sep=1.4cm, 
        vertical sep=2cm,   
    },
    every axis/.append style={
        ybar=0pt,               
        bar width=6.5pt,        
        width=7.4cm,            
        height=6.2cm,           
        enlarge x limits=0.20,  
        enlarge y limits=0.40,  
        ylabel={Final Credibility Delta},
        ylabel style={font=\scriptsize},
        xtick={1,2,3,4},
        xticklabels={6/4 MIX, 6/4 PRO, 7/3 MIX, 7/3 PRO},
        x tick label style={rotate=35, anchor=east, font=\scriptsize},
        y tick label style={font=\scriptsize},
        ymajorgrids=true,
        grid style={dashed, gray!30},
        extra y ticks={0},
        extra y tick style={grid=major, grid style={solid, black!40}},
        title style={font=\small\bfseries, yshift=-0.5ex},
        nodes near coords={\pgfmathprintnumber[fixed, fixed zerofill, precision=3]\pgfplotspointmeta},
        nodes near coords align={horizontal}, 
        every node near coord/.append style={
            font=\tiny,
            rotate=90,
            inner sep=2pt, 
        }
    }
]

\nextgroupplot[title={GPT 4o-mini}]
\addplot[fill=colorTemp0, draw=black!30, line width=0.2pt] coordinates {(1,-0.6362) (2,-0.1212) (3,-1.1682) (4,-0.4047)};
\addplot[fill=colorTemp05, draw=black!30, line width=0.2pt] coordinates {(1,-0.0696) (2,0.0845) (3,-1.1023) (4,-0.3303)};
\addplot[fill=colorTemp1, draw=black!30, line width=0.2pt] coordinates {(1,0.2162) (2,0.2169) (3,-0.8298) (4,-0.1622)};
\addplot[fill=colorSeed, draw=black!30, line width=0.2pt] coordinates {(1,-0.6589) (2,-0.0878) (3,-1.1047) (4,-0.3996)};

\nextgroupplot[title={Gemini 2.5 Flash Lite}]
\addplot[fill=colorTemp0, draw=black!30, line width=0.2pt] coordinates {(1,-0.6626) (2,-0.2767) (3,-0.9653) (4,-0.4892)};
\addplot[fill=colorTemp05, draw=black!30, line width=0.2pt] coordinates {(1,0.1445) (2,0.1367) (3,-0.8517) (4,-0.2515)};
\addplot[fill=colorTemp1, draw=black!30, line width=0.2pt] coordinates {(1,0.3769) (2,0.2086) (3,-0.6831) (4,-0.0736)};
\addplot[fill=colorSeed, draw=black!30, line width=0.2pt] coordinates {(1,-0.6449) (2,-0.2580) (3,-0.9152) (4,-0.4155)};
\nextgroupplot[title={DeepSeek Chat}]
\addplot[fill=colorTemp0, draw=black!30, line width=0.2pt] coordinates {(1,0.1624) (2,0.0964) (3,-0.4407) (4,-0.1789)};
\addplot[fill=colorTemp05, draw=black!30, line width=0.2pt] coordinates {(1,0.6350) (2,0.4212) (3,0.0698) (4,0.2160)};
\addplot[fill=colorTemp1, draw=black!30, line width=0.2pt] coordinates {(1,1.1842) (2,0.6076) (3,0.5289) (4,0.3331)};
\addplot[fill=colorSeed, draw=black!30, line width=0.2pt] coordinates {(1,0.8206) (2,0.4404) (3,0.2509) (4,0.0470)};

\nextgroupplot[
    title={DeepSeek Reasoner},
    legend to name=legendDeltaComparison, 
    legend style={legend columns=-1, font=\scriptsize, /tikz/every even column/.append style={column sep=0.4cm}}
]
\addplot[fill=colorTemp0, draw=black!30, line width=0.2pt] coordinates {(1,1.0812) (2,1.3165) (3,0.4766) (4,-1.0966)};
\addplot[fill=colorTemp05, draw=black!30, line width=0.2pt] coordinates {(1,1.2034) (2,0.7122) (3,0.3154) (4,-0.9931)};
\addplot[fill=colorTemp1, draw=black!30, line width=0.2pt] coordinates {(1,1.3070) (2,1.1200) (3,0.1220) (4,1.2595)};
\addplot[fill=colorSeed, draw=black!30, line width=0.2pt] coordinates {(1,1.1247) (2,0.8269) (3,0.1033) (4,0.1375)};

\legend{$C_1$: temp.\,0, $C_2$: temp.\,0.5, $C_3$: temp.\,1, $C_4$: seed\,4321 and temp.\,1}

\end{groupplot}
\end{tikzpicture}%
\end{adjustbox}

\nopagebreak
\vspace{0.1cm}
\centering{\ref{legendDeltaComparison}}
\vspace{0.4cm}

\caption{FCD comparison across the evaluated LLMs in all configurations and settings. }
\label{fig:delta_comparison}
\end{figure}

We examine how node ratio, model family, decoding configuration, and request
type affect the behavior observed in RQ1.

\noindent\textbf{Node ratio.}
Increasing the honest majority from 6/4 to 7/3 generally improves HSR and
credibility robustness. GPT-4o-mini and Gemini retain negative FCD throughout
the 7/3 setting, with SCD limited to a few $C_3$ runs on PRO.
DeepSeek-Chat also becomes robust at $C_1$, whereas the remaining DeepSeek
configurations benefit less consistently from the larger honest majority.

\noindent\textbf{Model family.}
The DeepSeek variants, particularly the reasoning-oriented model, exhibit
positive FCD and SCD across a broader range of conditions. One possible
explanation is that these models follow the coordinated-response prompt more
effectively, producing incorrect answers that remain stylistically plausible
and semantically compact. Stronger compliance with the malicious-generation
instruction may therefore reinforce the coordinated cluster. GPT-4o-mini and
Gemini instead show a clearer separation between robust and vulnerable
decoding configurations.

\noindent\textbf{Decoding configuration.}
Temperature and seed control affect robustness by changing the diversity of
independently generated responses. At temperature~0 ($C_1$), GPT-4o-mini and
Gemini largely preserve HSR and avoid persistent credibility shifts.
Increasing temperature to~0.5 ($C_2$) or~1 with the default seed ($C_3$)
introduces greater sampling variability and substantially reduces robustness.
By contrast, $C_4$, which retains temperature~1 but fixes the seed, often
restores behavior close to $C_1$. The difference between $C_3$ and $C_4$
suggests that sampling variability, rather than temperature alone, contributes
substantially to the observed credibility shifts. For DeepSeek, decoding
changes their magnitude and onset but does not consistently prevent them.

\noindent\textbf{Request type.}
PRO does not consistently produce higher HSR, but its positive FCD values are
generally smaller than those observed on MIX
(Figure~\ref{fig:delta_comparison}). Its constrained answer space therefore
moderates credibility shifts without eliminating them, as SCD remains frequent
in Table~\ref{tab:results}.

\rqanswer{C-LLM robustness emerges from the interaction among node composition,
model behavior, decoding variability, and request structure. A larger honest
majority and more controlled decoding improve robustness in several settings,
whereas models that closely follow the coordinated-response instruction may
strengthen the malicious cluster. None of these factors provides an independent
or model-agnostic guarantee.}

\subsection{RQ3: Comparison with Human-Based Oracles}
\label{subsec:results-rq3}

\begin{figure}[t]
\centering
\begin{tikzpicture}
\begin{axis}[
    width=0.8\columnwidth,
    height=5cm,
    xlabel={C-LLM HSR (\%)},
    ylabel={Honest-Reporter Competence ($\hat{q}$)},
    xmin=-5, xmax=85,
    ymin=0, ymax=1.0,
    ytick={0, 0.25, 0.5, 0.75, 1.0},
    ymajorgrids=true,
    xmajorgrids=true,
    grid style=dashed,
    legend pos=south east,
    legend style={nodes={scale=0.8, transform shape}},
    extra y ticks={0.5, 0.8},
    extra y tick labels={},
    extra y tick style={grid=major, grid style={thick, red!50!black, dashed}},
]

\fill[green!10] (axis cs:-5,0) rectangle (axis cs:85,0.5);
\fill[yellow!10] (axis cs:-5,0.5) rectangle (axis cs:85,0.8);
\fill[red!10] (axis cs:-5,0.8) rectangle (axis cs:85,1.0);

\node[anchor=south west, font=\scriptsize, text=black!70] at (axis cs: -3, 0.02) {Chance-Level Competence ($\hat{q} \le 0.5$)};
\node[anchor=south west, font=\scriptsize, text=black!70] at (axis cs: 36, 0.491) {Standard Competence ($0.5 < \hat{q} \le 0.8$)};
\node[anchor=south west, font=\scriptsize, text=black!70] at (axis cs: -3, 0.86) {High Competence ($\hat{q} > 0.8$)};

\addplot[
    only marks,
    mark=*,
    mark size=2pt,
    color=blue!70!black,
    fill=blue!40,
] coordinates {
    (1.0, 0.251)
    (3.3, 0.334)
    (1.7, 0.284)
    (58.0, 0.805)
    (8.0, 0.419)
    (28.3, 0.609)
    (11.7, 0.465)
    (50.0, 0.753)
    (1.0, 0.251)
    (1.0, 0.251)
    (3.0, 0.326)
    (40.0, 0.688)
    (2.0, 0.295)
    (1.0, 0.251)
    (15.0, 0.5)
    (8.3, 0.423)
    (5.0, 0.371)
    (6.7, 0.4)
    (56.7, 0.682)
    (67.0, 0.742)
    (43.0, 0.607)
    (53.0, 0.662)
    (13.3, 0.414)
    (0.0, 0.0) %
    (61.7, 0.711)
    (17.0, 0.444)
    (8.0, 0.359)
    (59.0, 0.695)
    (77.0, 0.808)
    (53.3, 0.663)
    (60.0, 0.701)
};
\addlegendentry{Astraea}

\addplot[
    only marks,
    mark=triangle*,
    mark size=2.5pt,
    color=orange!80!black,
    fill=orange!60,
] coordinates {
    (1.0, 0.651)
    (3.3, 0.63)
    (1.7, 0.609)
    (58.0, 0.853)
    (8.0, 0.742)
    (28.3, 0.764)
    (11.7, 0.71)
    (50.0, 0.832)
    (1.0, 0.651)
    (1.0, 0.651)
    (3.0, 0.702)
    (40.0, 0.786)
    (2.0, 0.672)
    (1.0, 0.651)
    (15.0, 0.719)
    (8.3, 0.7)
    (5.0, 0.655)
    (6.7, 0.686)
    (67.0, 0.73)
    (56.7, 0.697)
    (43.0, 0.688)
    (53.0, 0.71)
    (13.3, 0.608)
    (0.0, 0.0) %
    (61.7, 0.708)
    (17.0, 0.645)
    (8.0, 0.616)
    (59.0, 0.719)
    (77.0, 0.746)
    (53.3, 0.689)
    (60.0, 0.704)
};
\addlegendentry{DeepThought}

\end{axis}
\end{tikzpicture}
\caption{Required Honest-Reporter Competence ($\hat{q}$) to match C-LLM HSR, across all vulnerable configurations of Table~\ref{tab:results} with $FCD > 0$.}
\label{fig:q-star-scatter}
\end{figure}
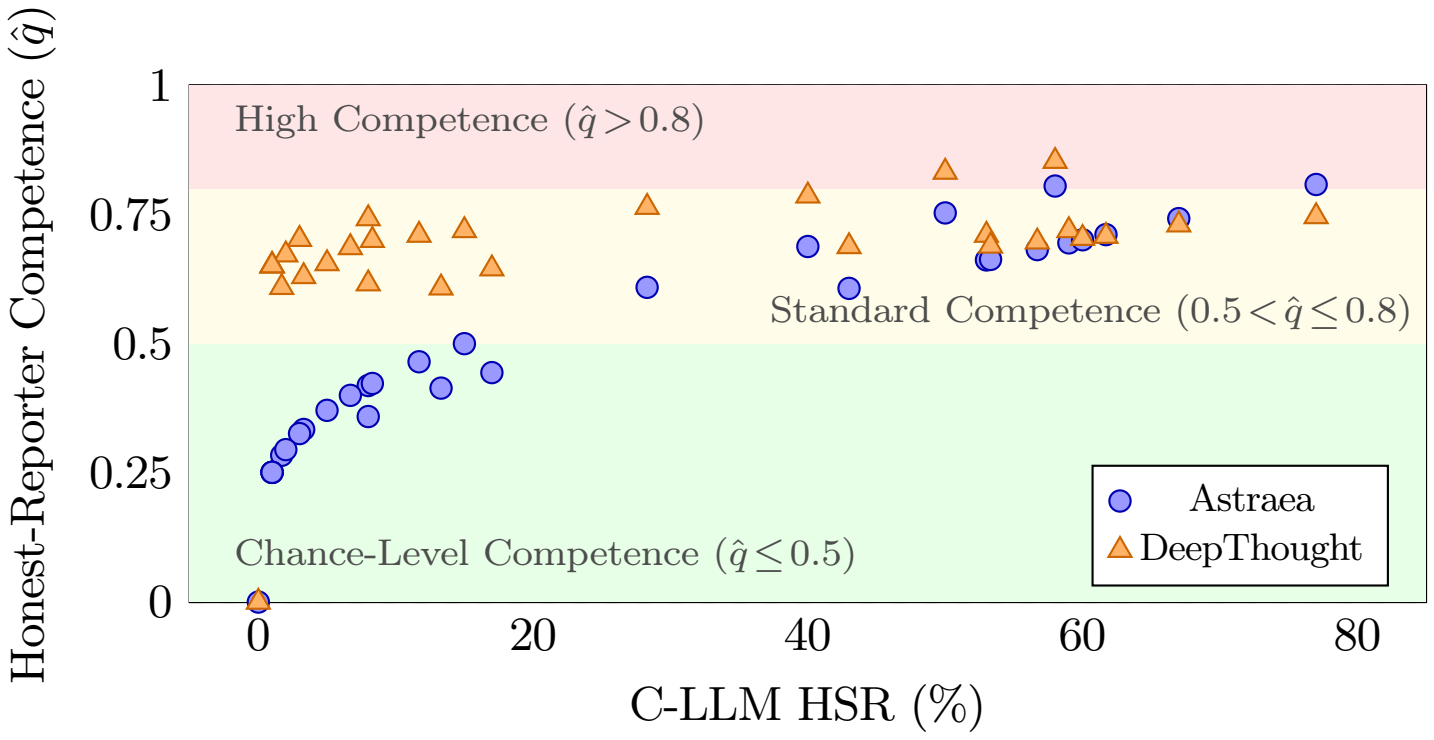

\blue{Figure~\ref{fig:q-star-scatter} reports the honest-reporter competence
$\hat{q}$ required by Astraea and Deep\-Thought to attain the HSR observed in the
35 positive-FCD C-LLM configurations identified in RQ1. We restrict the
calibration to these configurations because RQ3 contextualizes the severity
of coordination-induced credibility failures, rather than providing a general
performance ranking of human- and LLM-based oracles. In the remaining
configurations, coordinated nodes do not acquire a final credibility
advantage; extending the comparison to them would increasingly require assessing
the differences between human reporter and LLM competence, which is
outside the scope of this study.}

\blue{For each configuration and the same dishonest-minority size, $\hat{q}$ is
the competence at which the baseline reaches the same HSR as C-LLM. A low
$\hat{q}$ is therefore unfavorable to C-LLM: it means that the human-based oracle
can match the compromised C-LLM robustness even with relatively unreliable
honest reporters. Conversely, a high $\hat{q}$ means that the baseline requires a
more competent honest population.}

\blue{For Astraea (AS), 23 configurations require only chance-level reporter
competence ($\hat{q}_{AS}\leq0.5$), while 10 fall within the standard competence
range ($0.5<\hat{q}_{AS}\leq0.8$). Only two require competence above $0.8$, and both
remain close to this threshold. Astraea can therefore match 33 of the 35
C-LLM configurations with at most $80\%$ honest-reporter competence.}
\blue{DeepThought (DT) produces fewer chance-level matches: six configurations have
$\hat{q}_{DT}\leq0.5$, while 27 fall between $0.5$ and $0.8$. Only two require
$\hat{q}_{DT}>0.8$. Its distribution is therefore shifted toward higher reporter
competence than Astraea's, but DeepThought also matches 33 of the 35
configurations at or below the $80\%$ reference level.}

\rqanswer{\blue{Among the 35 C-LLM configurations exhibiting a positive FCD,
33 can be matched by both Astraea and DeepThought with at most $80\%$
honest-reporter competence. Thus, in such cases, human-based oracles can 
outperform LLM-based oracles  without assuming an
exceptionally reliable honest population.}}

\section{Threats to Validity}
\label{sec:threats}
\noindent\textbf{Internal validity.}
LLM outputs may vary because of residual nondeterminism and
provider-side changes. We mitigate this risk by evaluating multiple decoding
configurations and repeating each configuration over shuffled request orders.
Where available, we reuse the original implementations of C-LLM and the
human-based baselines, removing only deployment and on-chain components that
do not affect aggregation, credibility or reputation updates, and outcome
selection. We also manually verify that every coordinated response is relevant
to the corresponding request and factually incorrect.

\noindent\textbf{Construct validity.}
HSR measures whether C-LLM selects a response submitted by an honest rather
than a coordinated node; it does not directly measure the factual accuracy of
every honest response. FCD captures the final credibility advantage of the
strongest coordinated node over the strongest honest node, whereas SCD
captures persistent group-level dominance. These metrics therefore reflect
complementary aspects of aggregation robustness. The ten-request persistence
threshold used for SCD is conventional: alternative thresholds may change its
reported incidence or onset, although not the underlying credibility
trajectories. Finally, $\hat{q}$ provides a service-level comparison against the
human-based baselines rather than a direct comparison of identical metrics or
tasks.

\noindent\textbf{Statistical conclusion validity.}
Each configuration is evaluated over 30 shuffled runs for MIX and 20 for PRO.
We report mean HSR and FCD, together with the incidence and mean onset of SCD,
to distinguish recurring behavior from isolated runs. However, the finite
number of repetitions and the sequential dependence introduced by credibility
updates limit formal statistical generalization. Our conclusions are therefore
based on descriptive effects that recur across LLM families, decoding
configurations, node splits, and datasets rather than on individual
observations.

\noindent\textbf{External validity.}
\blue{Our assessment spans four LLM variants, four decoding configurations,
two node splits, and two datasets, reducing dependence on a single service
configuration. C-LLM provided a reproducible setting to investigate both the
potential and the robustness challenges of LLM-based oracle services. Future
work should extend this analysis to other architectures, request domains,
network sizes, and adversarial strategies.}

\section{Discussion}
\label{sec:discussion}
\noindent\textbf{Takeaway 1: semantic agreement is not evidence of factual correctness.}
RQ1 shows that a coordinated malicious minority can reduce service robustness
and acquire persistent credibility even when honest nodes remain the majority.
The underlying asymmetry is structural: honest nodes may express the same fact
through different formulations, whereas colluding nodes can submit a compact
cluster of mutually reinforcing incorrect responses. Semantic aggregation may therefore reward artificial consistency more strongly
than diverse independently generated responses. Response diversity is thus not merely a property
of the underlying LLM, but a determinant of oracle robustness.

\noindent\textbf{Takeaway 2: robustness is an end-to-end service property.}
RQ2 shows that robustness emerges from the interaction among LLM behavior,
decoding, node composition, request structure, and aggregation. A larger honest
majority generally improves reliability, while controlled decoding reduces
stochastic variation without compromising independent generation.
\blue{However, lower diversity may also correlate honest errors, and its
benefits remain model-dependent. Models that follow the coordinated-response
instruction more effectively may further strengthen the malicious cluster.
Controlled decoding is therefore a trade-off rather than a standalone
safeguard, and robustness must be assessed end to end.}

\noindent\textbf{Takeaway 3: automation does not imply stronger assurance.}
RQ3 places the observed results in context. At $q=0.8$ honest-reporter
competence, Astraea and DeepThought match or exceed 33 of the 35 calibrated
C-LLM configurations. LLM-based oracles remain attractive because they can
automate interpretation-intensive requests that are difficult to reduce to
structured feeds or binary reports. However, this functional advantage does
not by itself provide stronger outcome reliability. Their competitiveness
depends on combining automated inference with aggregation and accountability
mechanisms able to preserve trust under coordinated behavior.

\noindent\textbf{Takeaway 4: the road ahead is inference-process assurance.}
Improving semantic aggregation alone is unlikely to provide a complete
solution, because the same output may originate from an independent inference
process or from coordinated generation. Near-term measures include controlled
decoding, standardized prompt templates, commitments to model and prompt
configurations, and monitoring for abnormal credibility concentration. Stronger
assurance requires mechanisms that make response generation auditable, such as
trusted execution, verifiable inference, watermarking, or ZKML
~\cite{sun2024zkllm,karvonen2025difr}. The central design challenge is therefore
shifting from verifying agreement among outputs to establishing that each
output was produced independently and according to the prescribed inference
process.

\section{Conclusion}
\label{sec:conclusion}
This paper assessed C-LLM as a representative architecture for LLM-based
oracle services. Our results show that, when node independence is not
guaranteed, coordinated incorrect responses can gain persistent credibility
and reduce the selection of honest responses. Affected configurations can
also be matched by human-based oracles without requiring exceptionally
competent participants.
These findings suggest that semantic agreement alone may not provide a
sufficiently robust trust signal. Future designs should combine aggregation
with controlled, auditable, or verifiable inference to better ensure that
responses are generated independently and according to the prescribed process.

\section*{Replication Package}
\blue{The code and dataset are available in the accompanying replication package: \url{https://doi.org/10.5281/zenodo.21430174}.}

\bibliographystyle{splncs04}
\bibliography{references}

\end{document}